\documentclass[journal,10pt]{IEEEtran}
\usepackage[T1]{fontenc}
\usepackage{microtype,flushend,placeins}
\usepackage{amsmath,amssymb,booktabs,graphicx,array}
\usepackage[hidelinks]{hyperref}
\usepackage{tikz}

\newcommand{\diag}{\operatorname{diag}}
\newcommand{\col}{\operatorname{col}}
\newcommand{\re}{\operatorname{Re}}
\newcommand{\im}{\operatorname{Im}}

\begin{document}
\newcommand{\papertitle}{Optimal Operation Strategy III: Transient Performance for the Optimal Cost}
\title{\papertitle}
\hypersetup{pdftitle={\papertitle}}
\author{Qianxi~Tang\thanks{Qianxi Tang is with the School of Electrical and Electronic Engineering, Huazhong University of Science and Technology, Wuhan, China.}}
\maketitle
\begin{abstract}
When does a better inverter transient lower a microgrid's operating cost? At fixed dispatch, we price the missed delivery at each device, the worst overshoot across devices, and system standby until settling. In a 180-ms fault, one setting settles .25~s sooner yet raises the event bill by EUR~.00116 because its peak increases. When dispatch can change, we select the least-cost schedule and damping that meet the operator's transient limits. In a four-inverter simulation, retuning reduces the worst overshoot of a 1.00-MW offer from .640 to .561~MW, below a .600-MW ceiling. The operator can buy .15~MW more from the cheaper generator and save EUR~8.71 in an hour with free tuning. We test 48 combinations of load, line impedance, fault duration, generation price and tuning fee. Over an illustrative 24-hour schedule with priced damping, joint selection costs EUR~2270.41. It saves EUR~75.00 (3.20\%) against transient-screened economic dispatch at the installed damping ($k=.50$) and EUR~9.00 (0.39\%) against dispatch with small-signal damping optimization. The best constant damping setting ($k=.75$) costs EUR~3.00 more than joint selection. The saving against installed damping comes principally from substituting cheaper generation. The saving against modal tuning comes from purchasing only the damping needed in each hour. With free damping, modal tuning and joint selection attain the same daily cost. Independent nonlinear simulation verifies the feasible choices.
\end{abstract}
\begin{IEEEkeywords}Contraction analysis, inverter control, microgrid operation, power delivery, transient performance.\end{IEEEkeywords}

\section{The operating decision and the microgrid model}
A microgrid operator can buy another 0.15~MW from a low-cost inverter, displacing generation at a more expensive balancing unit. Both units can supply their requested steady-state powers. The obstacle is a fault: at the proposed schedule, the low-cost unit's damping allows an excursion above the operator's limit. What is it worth to improve that response before the next hour's energy is purchased?

We answer two questions. \emph{First, at the same dispatch, how do changes in overshoot, settling time, and delivered power change the event bill?} Each inverter's missed MWh has a price. A peak excursion or an extra second of settling also has a price if it triggers an excursion charge or prolongs paid standby. \emph{Second, can the operator lower overall operating cost by changing the controller and then choosing the least-cost dispatch that meets the transient limits?} Here the value can arise even if no one pays directly for overshoot or settling. A smaller excursion can make an inexpensive generator's offer usable for the entire scheduling interval.

Two related operating decisions illustrate the distinction. Badesa \emph{et al.} price frequency-response services with different delivery times~\cite{badesa}. Yuan \emph{et al.} constrain microgrid dispatch by a transient stability index~\cite{yuan}. Here an operator can change the inverter damping before committing to a schedule. We compare both the measured event charge and the attainable generation purchase under that decision (Fig.~\ref{fig:dispatch}).

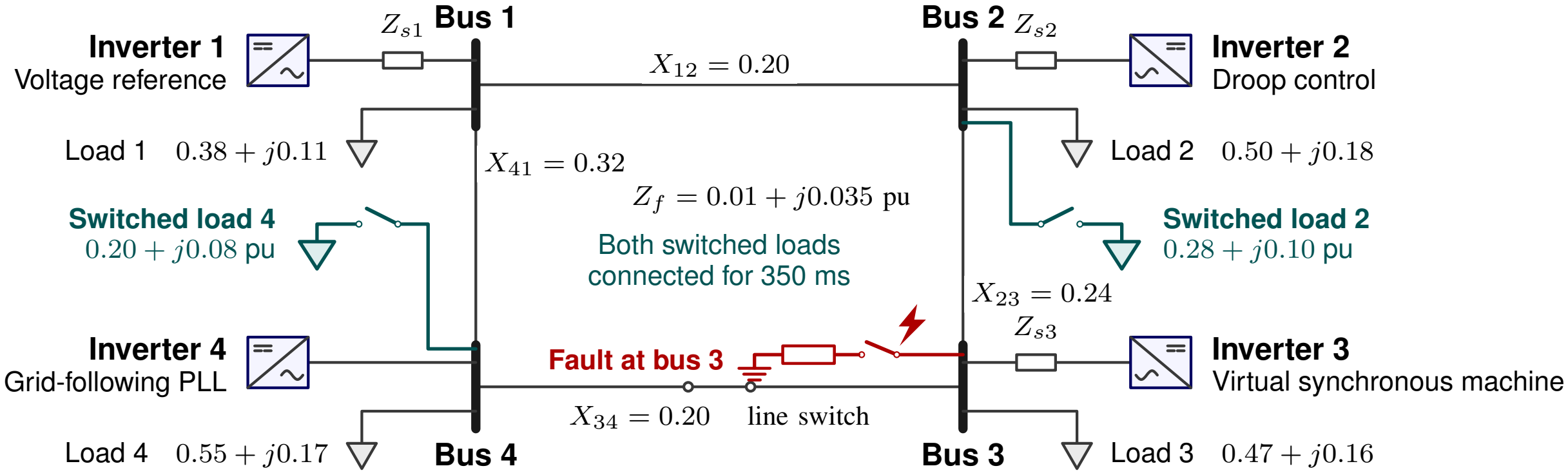
\begin{figure*}[!t]\centering
\begin{tikzpicture}[
    x=1cm,y=1cm,line cap=round,line join=round,
    wire/.style={draw=black!78,line width=.8pt},
    busbar/.style={draw=black!90,line width=2.7pt},
    device/.style={draw=blue!38!black,fill=blue!4,line width=.8pt},
    name/.style={font=\small\bfseries\sffamily},
    detail/.style={font=\footnotesize\sffamily},
    lineparam/.style={font=\footnotesize,fill=white,inner sep=2pt}]
\draw[wire] (-2.50,1.55)--node[lineparam,above]{$X_{12}=0.20$}(2.50,1.55);
\draw[wire] (2.50,1.15)--node[lineparam,right,pos=.76]{$X_{23}=0.24$}(2.50,-1.15);
\draw[wire] (2.50,-1.55)--(.32,-1.55) (-.32,-1.55)--(-2.50,-1.55);
\draw[wire] (-.32,-1.55)--(.32,-1.55);
\foreach \xx in {-.32,.32}{\draw[wire,fill=white] (\xx,-1.55) circle (.045);}
\node[lineparam,below] at (0,-1.67) {$X_{34}=0.20$ \quad line switch};
\draw[wire] (-2.50,-1.15)--node[lineparam,right,pos=.82]{$X_{41}=0.32$}(-2.50,1.15);
\foreach \bus/\side/\row/\ctrl/\lp/\lq in
  {1/-1/1/Voltage reference/0.38/0.11,2/1/1/Droop control/0.50/0.18,
   3/1/-1/Virtual synchronous machine/0.47/0.16,4/-1/-1/Grid-following PLL/0.55/0.17}{
  \begin{scope}[shift={(\side*2.50,\row*1.55)}]
    \draw[busbar] (0,-.43)--(0,.43);
    \ifnum\row=1
      \node[name,above] at (0,.46) {Bus \bus};
    \else
      \node[name,below] at (0,-.46) {Bus \bus};
    \fi
    \ifnum\side=1 \def\outanchor{west}\else \def\outanchor{east}\fi
    \draw[wire] (0,.25)--(\side*1.72,.25);
    \ifnum\bus<4
      \draw[wire,fill=white] (\side*.55,.17) rectangle (\side*.95,.33);
      \node[detail,above] at (\side*.75,.37) {$Z_{s\bus}$};
    \fi
    \begin{scope}[shift={(\side*2.03,.25)},xscale={-1*(\side)}]
      \draw[device] (-.31,-.26) rectangle (.31,.26);
      \draw[wire] (-.31,-.26)--(.31,.26);
      \draw[wire] (-.24,.17)--(-.07,.17) (-.24,.12)--(-.17,.12) (-.14,.12)--(-.07,.12);
      \draw[wire] (.035,-.13) sin (.09,-.085) cos (.145,-.13)
                                sin (.20,-.175) cos (.255,-.13);
    \end{scope}
    \node[name,anchor=\outanchor] at (\side*2.43,.39) {Inverter \bus};
    \node[detail,anchor=\outanchor] at (\side*2.43,.03) {\ctrl};
    \draw[wire] (0,-.25)--(\side*1.17,-.25)--(\side*1.17,-.58);
    \draw[wire,fill=black!8] (\side*1.17-.15,-.58)--(\side*1.17+.15,-.58)
                            --(\side*1.17,-.84)--cycle;
    \node[detail,anchor=\outanchor] at (\side*1.39,-.70)
        {Load \bus\quad $\lp+j\lq$};
  \end{scope}
}
\foreach \side/\bus/\tap/\pd/\qd in
  {1/2/1.16/0.28/0.10,-1/4/-1.16/0.20/0.08}{
  \begin{scope}[xscale=\side]
    \draw[teal!65!black,line width=1pt]
       (2.50,\tap)--(2.99,\tap)--(2.99,.12)--(3.30,.12)
       (3.70,.12)--(4.13,.12)--(4.13,-.06);
    \draw[teal!65!black,line width=1.1pt] (3.30,.12)--(3.62,.28);
    \draw[teal!65!black,fill=white] (3.30,.12) circle (.029) (3.70,.12) circle (.029);
    \draw[teal!65!black,fill=teal!13,line width=1pt]
       (3.95,-.06)--(4.31,-.06)--(4.13,-.34)--cycle;
  \end{scope}
  \ifnum\side=1 \def\outanchor{west}\else \def\outanchor{east}\fi
  \node[detail,text=teal!65!black,anchor=\outanchor] at (\side*4.43,.18)
       {\bfseries Switched load \bus};
  \node[detail,text=teal!65!black,anchor=\outanchor] at (\side*4.43,-.16)
       {$\pd+j\qd$ pu};
}
\foreach \fy/\col/\pattern/\faultname in
   {-1.22/red!68!black/solid/Fault at bus 3}{
  \begin{scope}[shift={(0,\fy)}]
    \draw[\col,\pattern,line width=1pt] (2.50,0)--(1.82,0);
    \draw[\col,line width=1.1pt] (1.82,0)--(1.51,.13);
    \draw[\col,fill=white] (1.82,0) circle (.028) (1.46,0) circle (.028);
    \draw[\col,\pattern,line width=1pt] (1.43,0)--(1.18,0)
                     (.65,0)--(.36,0)--(.36,-.135);
    \draw[\col,fill=white,line width=.85pt] (.65,-.09) rectangle (1.18,.09);
    \draw[\col,line width=.85pt] (.20,-.14)--(.52,-.14)
                   (.25,-.20)--(.47,-.20) (.30,-.26)--(.42,-.26);
    \node[detail,text=\col,anchor=east] at (.17,-.05) {\bfseries\faultname};
  \end{scope}
}
\node[lineparam,fill=none] at (.53,.37) {$Z_f=0.01+j0.035$ pu};
\node[detail,text=teal!65!black,align=center] at (0,-.25)
     {Both switched loads\\connected for 350 ms};
\fill[red!68!black] (2.03,-.70)--(1.84,-.93)--(1.95,-.93)
                     --(1.85,-1.13)--(2.12,-.86)--(2.00,-.86)--cycle;
\end{tikzpicture}
\caption{Four separately metered inverters on a 1-MVA base. Labels on the ring give base line reactances. The shunt at bus~3 represents the balanced three-phase fault. The supplementary unbalanced test connects only phases $b$ and $c$ at that bus. The switched loads at buses~2 and 4 operate together. For the line-opening test, only the switch on branch 3--4 opens.}\label{fig:ring}
\end{figure*}

In Fig.~\ref{fig:ring}, units~2--4 take active and reactive power commands while unit~1 balances demand and network losses. We vary the damping of the virtual synchronous machine at bus~3. Within a schedule this changes the trajectory after a disturbance while preserving the equilibrium. Across schedules it changes which offers clear the same performance screen. Table~\ref{tab:method-results} compares the decisions of the conventional and proposed methods on the same four-inverter network. The scheduling interval is one hour. Monetary results use illustrative generation offers and service terms.

\subsection{From converter dynamics to terminal power}
In a local rotating frame define $J=\left[\begin{smallmatrix}0&-1\\1&0\end{smallmatrix}\right]$ and $\mathcal D_\omega a=\dot a+\omega Ja$. The averaged bridge voltage $u$, converter-side current $i_f$, filter voltage $v_c$, grid-side current $i_g$, and PCC voltage $v_b$ satisfy
\begin{align}
L_f\mathcal D_\omega i_f &= u-R_fi_f-v_c,\\
C_f\mathcal D_\omega v_c &= i_f-i_g,\\
L_g\mathcal D_\omega i_g &= v_c-R_gi_g-v_b .
\end{align}
The voltage controller of a grid-forming unit or the outer power controller of a grid-following unit supplies a current request $i^0$. A radial limiter gives $i^\star=i^0\min(1,I_{\rm lim}/\|i^0\|)$ for $i^0\ne0$ and zero otherwise. The inner current loop drives $i_f$ toward that reference. A branch from bus $a$ to $b$ obeys $L_{ab}\mathcal D_{\omega_b}i_{ab}=v_a-v_b-R_{ab}i_{ab}$ in the common frame. Kirchhoff's current law sums branch currents and local shunt currents at each bus. These equations identify dynamics relevant to converter protection and locate the delivery meter on the network side of the filter. In peak-valued $dq$ coordinates its powers are $p=\tfrac32 v_b^\top i_g$ and $q=-\tfrac32(Jv_b)^\top i_g$.

\subsection{Four-state model used for dispatch evaluation}
The numerical study represents the inner loops, filters and branches by balanced fundamental-frequency sources and impedances. The reference, droop and virtual synchronous machine (VSM) operate as voltage sources. The fourth unit injects current synchronized by a phase-locked loop (PLL). In configuration $\sigma$, let $Y_\sigma$ contain line and shunt admittances, and let $y_{i\sigma}$ be the three source admittances. With $e_i=E_i e^{j\delta_i}$ and $\delta_1=0$, the bus solution is
\begin{align}
Z_\sigma &= [Y_\sigma+\diag(y_{1\sigma},y_{2\sigma},y_{3\sigma},0)]^{-1},\\
v &= Z_\sigma\,\col(y_{1\sigma}e_1,y_{2\sigma}e_2,y_{3\sigma}e_3,I_4),\\
I_i &= y_{i\sigma}(e_i-v_i),\quad i=1,2,3,\\
I_4 &= \overline{S_4^\star}e^{j\delta_4}/|v_{4,e}|,\quad S_i=v_i\overline{I_i}.
\end{align}
The scheduling power flow fixes $E_1=1.04$~pu, solves the three specified $P$--$Q$ injections, and initializes $E_{2,3}$, the phase angles, and $|v_{4,e}|$. Terminal power is positive for injection. On the common 1-MVA base the numerical values of $P_i=\re S_i$ and $Q_i=\im S_i$ are MW and Mvar. For the four dynamic states the equations are
\begin{align}
\dot\delta_2&=16(P_2^\star-P_2), & \dot\delta_3&=\omega_3,\\
.022\dot\omega_3&=P_3^\star-P_3-D\omega_3, &
\dot\delta_4&=24\im(v_4e^{-j\delta_4}),
\end{align}
where $D=.055+.21k$. Varying $k$ changes damping while preserving the equilibrium at a given network impedance. Within each configuration the local PCC frequency is $f_i=50+\im(\bar v_i\dot v_i)/(2\pi|v_i|^2)$ in Hz. We differentiate the phasor solution with $Z_\sigma$ fixed and use one-sided frequencies at switching instants. The event-mode source impedances and a terminal-current acceptance limit approximate fault response. The simulation resolves the outer controls and their coupling through the network. Switching ripple, current-loop saturation dynamics and protection timing require a higher-order implementation.

\begin{figure}[t]\centering\includegraphics[width=\columnwidth]{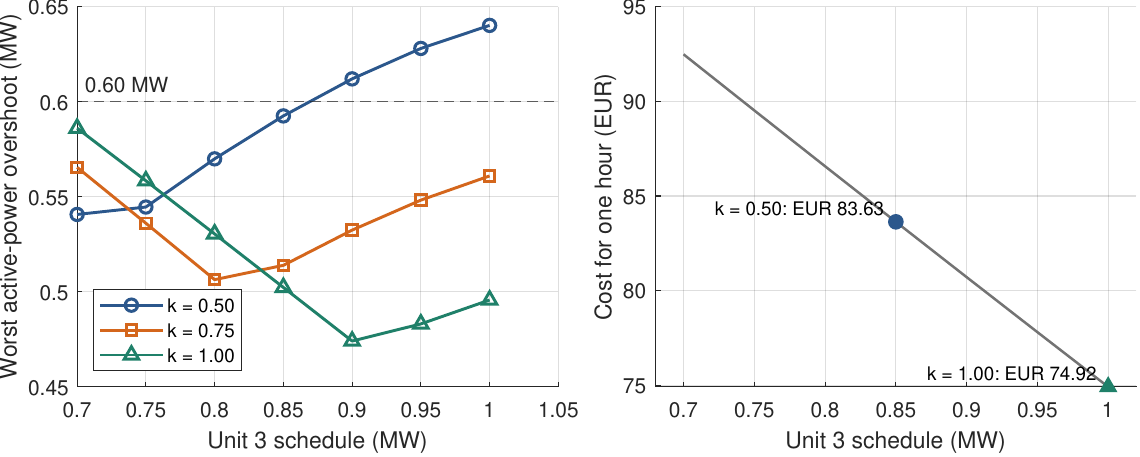}
\caption{Improved damping makes the 1.00-MW offer eligible under the .600-MW overshoot ceiling. At left each point is the largest overshoot among the four events at that schedule. At right the curve gives the hourly generation purchase and the markers identify the least-cost eligible purchases for $k=.50$ and $1$, including expected missed delivery. The intermediate setting $.75$ admits the same 1.00-MW purchase.}\label{fig:dispatch}\end{figure}

\section{Mapping transient performance to operating cost}
\subsection{Valuing delivered power}
For a disturbance $c$ and controller setting $k$, let $P_{ic}(t;k)$ be active power in MW at settlement point $i$. A device with a scheduled injection $P_i^{\rm sch}(t)$ and a one-sided delivery obligation incurs
\begin{align}
 E_{ic}(k)&=\frac{1}{3600}\int_0^{T_c}[P_i^{\rm sch}(t)-P_{ic}(t;k)]_+\,dt,\\
 B_c(k)&=\frac{1}{3600}\sum_i\int_0^{T_c}\pi_i(t)
 [P_i^{\rm sch}(t)-P_{ic}(t;k)]_+\,dt .
 \label{eq:settle}
\end{align}
Time is in seconds, $E_{ic}$ is in MWh, and $\pi_i(t)$ is in currency/MWh. The positive part values energy missed under this particular contract. A symmetric tracking charge or a signed imbalance settlement would require its own integrand. The horizon starts when the disturbance is applied and includes the fault and the recovery period.

For one aggregate contract replace the sum of separately clipped deficits by $[\sum_i(P_i^{\rm sch}-P_{ic})]_+$. For a common nonnegative price the aggregate bill cannot exceed the sum of the individual bills, since $[\sum_i d_i]_+\le\sum_i[d_i]_+$. Device-specific prices require settlement at the specified meters. 

\subsection{What one MW of overshoot and one second of settling cost}
For each event define the measured active-power overshoot in MW as $O_c=\max_{i,t}[P_{ic}(t)-P_i^\star]_+$. The maximum covers all four meters from application to the end of the record. The settling time $t_{s,c}$ runs from circuit restoration to the first sample after which every $P_i,Q_i,|v_i|,f_i$ stays within its tolerance through the end of the record. The tolerances are 0.02~MW, 0.02~Mvar, 0.02~pu and 0.10~Hz. Thus a voltage or frequency excursion can extend standby time even after the active-power deficit has disappeared.

Consider a contract that charges $r_O$ EUR per excess MW once per event at the worst meter, above an allowance $O_b$. A separate standby service keeps $R_s$ MW available until settling. The first $t_b$ seconds after restoration are included in the base fee. Additional time is billed pro rata at $\rho$ EUR per MW-hour of availability. Standby is held available throughout the delay and injects no power in this example. With $r_t=\rho R_s/3600$~EUR/s, the event cost in euros is
\begin{align}
 C_{O,c}&=r_O[O_c-O_b]_+,\qquad
 C_{t,c}=r_t[t_{s,c}-t_b]_+,\nonumber\\
 C_c&=B_c+C_{O,c}+C_{t,c}.\label{eq:map}
\end{align}
The three charges pay for distinct obligations covering energy delivery, peak compliance, and standby availability. An energy-only contract sets $r_O=r_t=0$. Hard operating limits are checked separately, so payment cannot make an ineligible setting admissible.

Above the two allowances, reducing the peak by $\Delta O$ MW saves $r_O\Delta O$~EUR, and reducing settling by $\Delta t$ seconds saves $r_t\Delta t$~EUR on the corresponding service. The marginal rate for each service is zero below its allowance. A change crossing an allowance earns savings only on its billable portion. For settings $a$ and $b$, define $x_j=[O_j-O_b]_+$ and $d_j=[t_{s,j}-t_b]_+$. If $x_b>x_a$ and $d_b<d_a$, the event-cost ranking switches at the peak price
\begin{equation}
 r_O^\times=\frac{B_a-B_b+r_t(d_a-d_b)}{x_b-x_a}.
 \label{eq:crossover}
\end{equation}
Below a positive $r_O^\times$, the faster setting has the smaller bill. At equality the two event costs coincide. The measured change in $B$ is needed because retuning also changes the depth and timing of each inverter's power deficit.

\subsection{Estimating the energy charge from transient measurements}
To test how much the two performance measures tell us about the energy bill itself, split $B_c$ at restoration into the observed disturbance-on charge $B_c^{\rm on}$ and the subsequent charge $B_c^{\rm rec}$. For positive $O_c$ and $t_{s,c}$, the ratio
\begin{equation}
 g_c(k)=\frac{B_c^{\rm rec}(k)}{O_c(k)t_{s,c}(k)}
 \label{eq:shape}
\end{equation}
has units EUR/(MW\,s). To interpret it, change variables in \eqref{eq:settle} to $z=(t-t_{\rm clear})/t_{s,c}$ and divide each positive power deficit by $O_c$. Then $g_c$ is the integral of those normalized deficits, weighted by the meter prices and divided by 3600. The upper limit is the post-event record length divided by $t_{s,c}$. A peak above schedule is used as a waveform scale. Its relation to deficits below schedule depends on how the units share power throughout the event.

If this normalized area varies little with tuning, one reference run at $k_0$ for the same event, network, and tariffs gives the estimate
\begin{equation}
 \widehat B_c(k)=B_c^{\rm on}(k)+g_c(k_0)\,O_c(k)t_{s,c}(k).
 \label{eq:energy-estimate}
\end{equation}
Here the on-event charge is metered or simulated for the candidate setting. Only the recovery charge is estimated. Within this approximation the marginal recovery cost per MW is $g_c(k_0)t_{s,c}$ and the marginal cost per second is $g_c(k_0)O_c$. The simulation study tests the constant-area assumption on settings excluded from calibration. Two traces with equal peaks and settling times can have different energy bills because they can spend different lengths of time below schedule. When either scale is zero the integral in \eqref{eq:settle} remains defined.

\subsection{When an improvement lowers hourly operating cost}
Let $u$ denote the scheduled injections, $k$ the damping setting and $\mathcal U(k)$ the schedules that meet the static and transient limits for every prescribed event. Let $c_i$ be a generation offer in EUR/MWh, $h_c$ the probability of event $c$ in the hour, and $K(k)$ the configuration fee for the hour. Define
\begin{align}
 G(u)&=(1\,{\rm h})\sum_i c_i P_{i,e}(u),\\
 J^\star(k)&=K(k)+\min_{u\in\mathcal U(k)}
       \left\{G(u)+\sum_c h_c C_c(u,k)\right\}.\label{eq:choice}
\end{align}
Generation is purchased at scheduled output. The event term in \eqref{eq:map} settles deviations from that purchase. At fixed $u$, $G$ cancels when comparing controllers. When dispatch is free, let $u_a,u_b$ attain the minima for settings $a,b$. The maximum extra hourly fee that the operator could justify for $b$ over $a$ is
\begin{equation}
 K_{\rm break}=G(u_a)-G(u_b)+\sum_c h_c[C_c(u_a,a)-C_c(u_b,b)].
 \label{eq:hour-benefit}
\end{equation}
This is a difference between two feasible operating policies. The first term can accrue throughout every scheduled hour even when no event occurs. The event probabilities weight only the second term. The sharing limit uses $H=\max_{i,t}|P_i-a_i\sum_jP_j|$, with $a_i=P_i^\star/\sum_jP_j^\star$. Section~\ref{sec:tests} gives the remaining admission tests.
\subsection{Bounding the delivery charge after entry into a contraction region}
On a smooth post-event mode with a nonsingular algebraic Jacobian, eliminate the bus variables and write $\dot x=F(x)$, $P_i=h_i(x)$, $F(x_e)=0$ and $h_i(x_e)=P_i^{\rm sch}$. Following the differential contraction criterion~\cite{con}, suppose the ellipsoid $\|R(x-x_e)\|\le r$ is invariant and $M=R^\top R\succ0$ satisfies
\begin{equation}
 J_F(x)^\top M+M J_F(x)\preceq-2\alpha M
 \label{eq:contr}
\end{equation}
there for a rate $\alpha>0$. The ellipsoid is convex. Integrating the differential-length inequality along a segment from $x_e$ and applying the output derivative bound $L_i=\sup\|\nabla h_i R^{-1}\|_2$ gives, for $s\ge t_e$,
\begin{equation}
 |P_i(s)-P_i^\star|\le L_i d_e e^{-\alpha(s-t_e)},\qquad
 d_e=\|R(x(t_e)-x_e)\|.
 \label{eq:powerbound}
\end{equation}
Here $t_e$ is a verified entry time. For $\pi_i\le\bar\pi_i$ and a constant equilibrium schedule, the entire post-record bill after $T\ge t_e$ is bounded by
\begin{equation}
 B_{>T}\le \frac{d_e e^{-\alpha(T-t_e)}}{3600\alpha}
              \sum_i\bar\pi_i L_i .
 \label{eq:tail}
\end{equation}
A measured or computed metric distance at $T$ can replace the propagated bound in the numerator. A persistent gap between schedule and equilibrium requires a steady-state charge.

For a scalar terminal output $y$ with a bounded derivative on the ellipsoid, define $L_y=\sup\|\nabla y R^{-1}\|_2$. Its post-entry deviation is at most $L_y d_e e^{-\alpha(t-t_e)}$. A sufficient time after entry to reach and remain within tolerance $\epsilon_y$ is
\begin{equation}
 \tau_y=\frac{1}{\alpha}\max\{0,\log(L_y d_e/\epsilon_y)\}
\end{equation}
when $L_y d_e>0$, and zero otherwise. Taking the maximum over the measured outputs bounds their joint settling delay after entry. For a sharing deviation $P_i-a_i\sum_jP_j$, one may use $L_{P_i}+|a_i|\sum_j L_{P_j}$ in the same estimate. Thus the rate controls an envelope on the late response. Neither that rate alone nor the entry time specifies the early power peak, which is evaluated over the entire simulated event.

The Appendix gives the contraction region and output bound used in the numerical tests.

\begin{figure*}[!t]\centering\includegraphics[width=.96\textwidth]{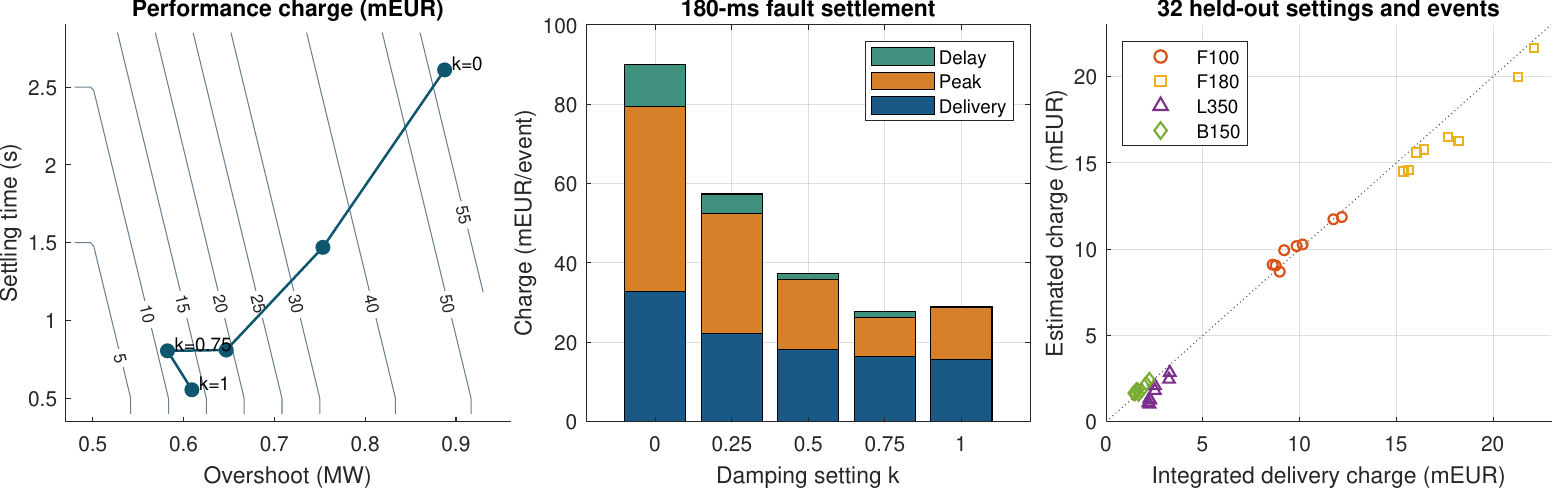}
\caption{From transient measurements to euros. The left panel overlays the five base-network F180 settings on contours of the peak-plus-delay charge in mEUR. The center panel adds the integrated delivery charge. The right panel compares estimates from \eqref{eq:energy-estimate} with integrated delivery charges on the 32 held-out runs. The diagonal denotes equality.}\label{fig:perf-map}\end{figure*}
\section{Simulation tests of event cost and hourly operating cost}\label{sec:tests}
\subsection{Operating points, events and performance requirements}
\begin{table}[t]\centering
\caption{Four-bus microgrid data on a common 1-MVA base. Load ratings refer to unit voltage.}
\label{tab:network}
\footnotesize\setlength{\tabcolsep}{4pt}\begin{tabular}{clcc}\toprule
Bus & Converter & Load $P^0+jQ^0$ & Source $R+jX$\\\midrule
1 & Isochronous voltage source & $.38+j.11$ & $.018+j.18$\\
2 & Active-power droop & $.50+j.18$ & $.022+j.22$\\
3 & Virtual synchronous machine & $.47+j.16$ & $.025+j.25$\\
4 & Grid-following current source & $.55+j.17$ & ---\\\bottomrule
\end{tabular}
\end{table}

The ring in Fig.~\ref{fig:ring} has $R/X=.10$ on every branch. We multiply all four line impedances by $\lambda=1$ or $1.25$. Loads are constant admittances with the unit-voltage ratings in Table~\ref{tab:network}. The schedules are $S_2^\star=.42+j.12$, $S_3^\star=.85+j.20$, and $S_4^\star=.32+j.06$ pu. Table~\ref{tab:op} gives the equilibria. The balancing power changes with network impedance because the loads draw voltage-dependent power. All four PCC frequencies at each equilibrium are 50~Hz. The static checks are $0.90\le |v_i|\le1.12$, $|I_i|\le1.3$, $P_i\ge0$ and $|S_i|\le1.35$ pu.
\begin{table}[t]\centering\caption{Pre-disturbance terminal operating points at the two line impedances. Power is in MW and Mvar, voltage in pu.}\label{tab:op}
\footnotesize\begin{tabular}{crrr|rrr}\toprule
&\multicolumn{3}{c|}{$\lambda=1$}&\multicolumn{3}{c}{$\lambda=1.25$}\\
Bus &$P$&$Q$&$|v|$&$P$&$Q$&$|v|$\\\midrule
1 & 0.2401 & 0.2393 & 0.9915 & 0.2293 & 0.2421 & 0.9912\\
2 & 0.4200 & 0.1200 & 0.9809 & 0.4200 & 0.1200 & 0.9778\\
3 & 0.8500 & 0.2000 & 0.9838 & 0.8500 & 0.2000 & 0.9813\\
4 & 0.3200 & 0.0600 & 0.9708 & 0.3200 & 0.0600 & 0.9652\\
\bottomrule\end{tabular}\end{table}
Each simulation starts at its equilibrium. F100 and F180 apply a three-phase shunt of $.01+j.035$ pu at bus~3 for 100 and 180~ms. Each of the three voltage sources adds $j.24$~pu of virtual impedance while the fault is present. L350 switches in extra load admittances of $.28-j.10$ and $.20-j.08$~pu at buses~2 and~4 for 350~ms. B150 opens branch 3--4 for 150~ms while the other three branches remain connected. In every case the original circuit is restored. The fixed-schedule study uses five values $k=0,.25,.50,.75,1$ and two networks, giving 40 event runs. In both economic studies we assign F100, F180, L350 and B150 probabilities $.04,.01,.05,.02$ in one hour with probability $.88$ of no event. Events are mutually exclusive within the hour.

A fourth-order Runge--Kutta solver uses steps of at most 5~ms with steps ending at each switching instant. Settlement runs from event onset to 8~s after restoration. Trapezoidal quadrature operates separately on each continuous segment. Both sides of a switching instant share a time stamp. Repeating all 40 tests at 2.5~ms changes the metered delivery charge $B_c$ by at most EUR~$1.89\times10^{-6}$ and the reported settling time by at most one fine step. All 40 event-level eligibility decisions agree at both resolutions. The admissible settings must enter the local contraction ellipsoid and meet all four limits in every event. We require $t_s\le1$~s, $O\le.60$~pu, $H\le.82$~pu, and $\max_{i,t}|I_i|\le2$~pu. The current limit is applied to the simulated terminal current.

\begin{figure*}[t]\centering\includegraphics[width=.90\textwidth]{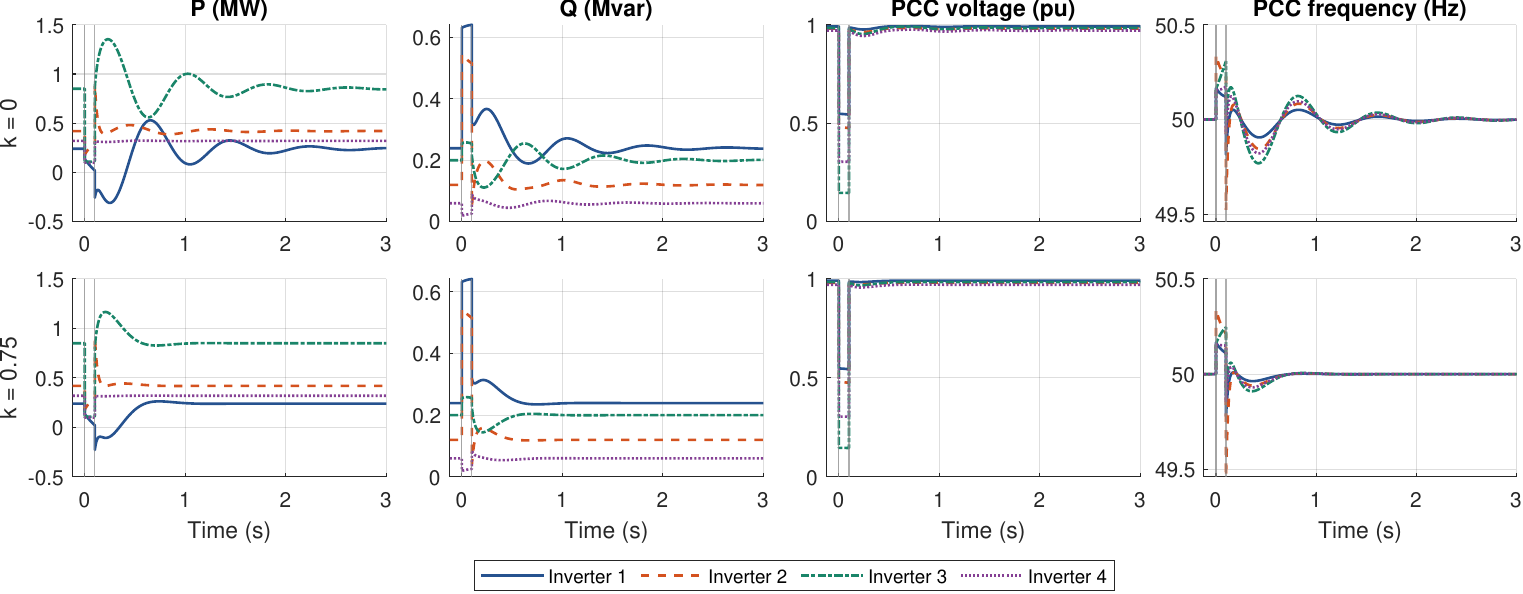}
\caption{F100, 100-ms fault at bus~3. Each column uses the same vertical scale for original damping (top) and the selected base-network setting (bottom). Vertical lines mark application and restoration.}\label{fig:fault100}\end{figure*}
\begin{figure*}[t]\centering\includegraphics[width=.90\textwidth]{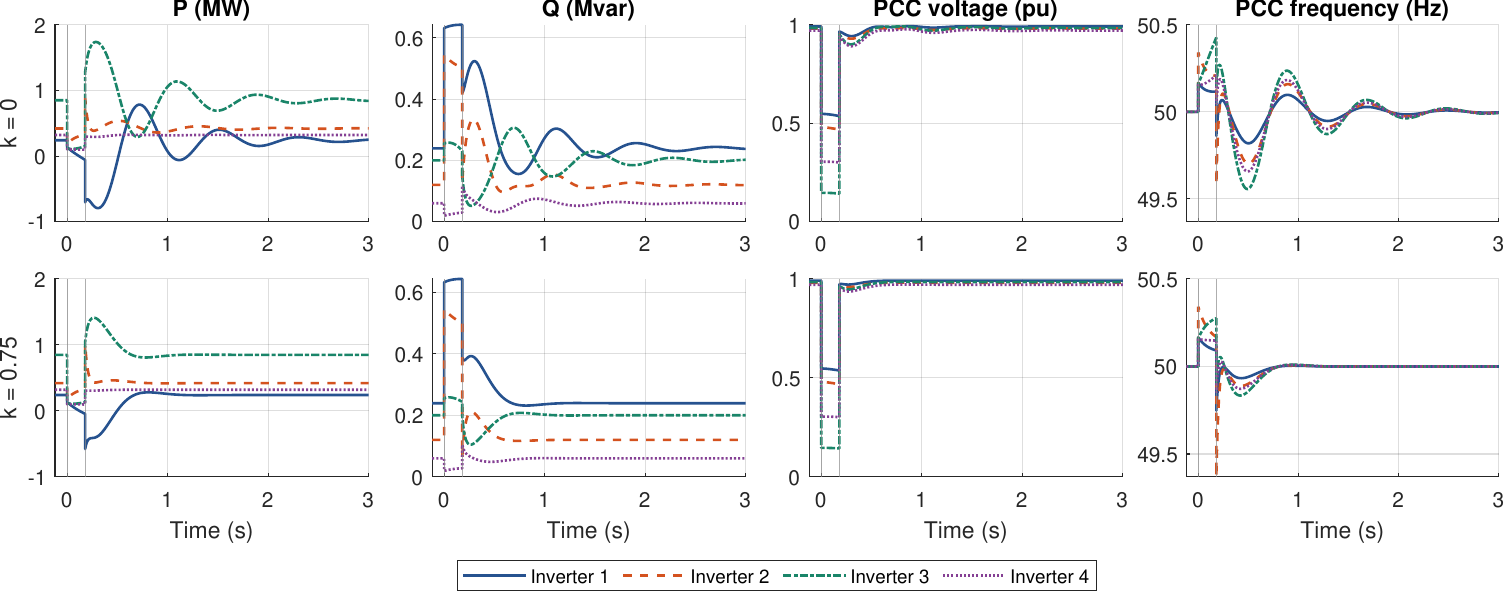}
\caption{F180, 180-ms fault at bus~3. Each column uses the same vertical scale for original damping (top) and the selected base-network setting (bottom). Vertical lines mark application and restoration.}\label{fig:fault180}\end{figure*}
\begin{figure*}[t]\centering\includegraphics[width=.90\textwidth]{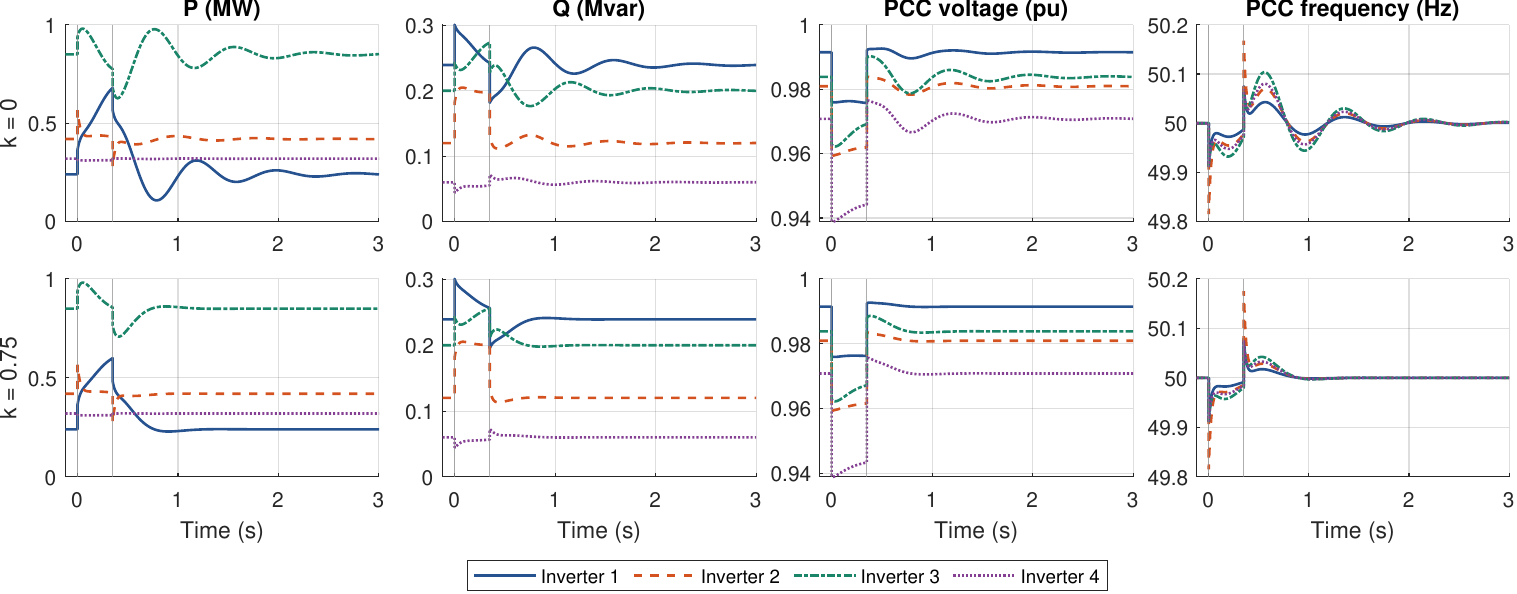}
\caption{L350, 350-ms load increase at buses~2 and~4. Each column uses the same vertical scale for original damping (top) and the selected base-network setting (bottom). Vertical lines mark application and restoration.}\label{fig:load350}\end{figure*}
\begin{figure*}[t]\centering\includegraphics[width=.90\textwidth]{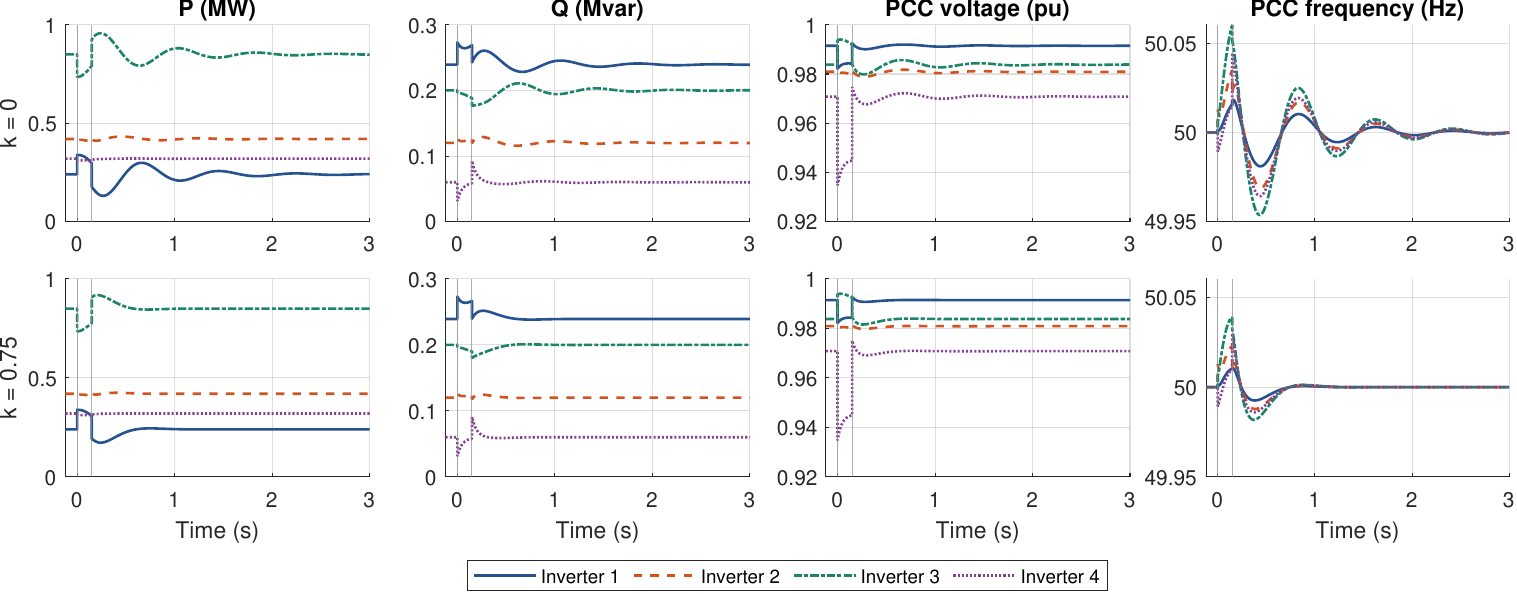}
\caption{B150, 150-ms opening of branch 3--4. Each column uses the same vertical scale for original damping (top) and the selected base-network setting (bottom). Vertical lines mark application and restoration.}\label{fig:line150}\end{figure*}

\subsection{Case I. What is a better transient worth at the same dispatch?}
We use a peak allowance $O_b=.50$~MW and a peak rate $r_O=.12$~EUR/MW per event. A standby block of $R_s=.20$~MW is priced at $\rho=90$~EUR/(MW\,h), after a $t_b=.50$~s grace period. These are illustrative contract terms. They give $r_t=.005$~EUR/s. Reducing an already billable peak by 0.10~MW saves EUR~.012 per event. Releasing the standby block one second earlier saves EUR~.005 if that entire second was billable. On this common 1-MVA base a 0.10-pu change in active power is 0.10~MW.

\begin{table}[!t]\centering
\caption{Base-network F180. Measured transient performance and the resulting components of the event bill. All charges are in mEUR ($1~\mathrm{mEUR}=10^{-3}$~EUR).}\label{tab:map}
\footnotesize\setlength{\tabcolsep}{3pt}\begin{tabular}{rrrrrrr}\toprule
$k$ &$O$ (MW)&$t_s$ (s)&Delivery $B$&Peak&Delay&Total\\\midrule
0.00 & 0.888 & 2.610 & 32.85 & 46.50 & 10.55 & 89.90\\
0.25 & 0.753 & 1.470 & 22.10 & 30.41 & 4.85 & 57.36\\
0.50 & 0.647 & 0.810 & 18.22 & 17.63 & 1.55 & 37.40\\
0.75 & 0.582 & 0.805 & 16.44 & 9.86 & 1.53 & 27.82\\
1.00 & 0.609 & 0.555 & 15.62 & 13.09 & 0.28 & 28.98\\
\bottomrule\end{tabular}\end{table}

In Table~\ref{tab:map}, changing $k$ from 0 to .75 cuts the peak from .88751 to .58216~MW. Both exceed the allowance, so the peak saving is $.12(.88751-.58216)=.03664$~EUR. The settling time falls from 2.610 to .805~s. Both exceed the grace period, so the time saving is $.005(2.610-.805)=.009025$~EUR. The metered delivery saving adds .01641~EUR. Together these changes lower the event bill from .08990 to .02782~EUR.

Figure~\ref{fig:perf-map} shows how price changes the interpretation of the waveforms. Raising $k$ from .75 to 1 saves another .250~s but adds .02689~MW of overshoot. Energy and standby together save .002065~EUR. At the assumed peak price, the extra excursion costs .003227~EUR and the total rises by .001163~EUR. Equation~\eqref{eq:crossover} gives a break-even peak price of .07677~EUR/MW per event. This is the price crossover for F180. The .60-pu hard limit still excludes $k=1$ on the base network. Halving the simulation step changes the three-component bill by less than .000015~EUR in each of the 40 runs.

\subsubsection{Checking the energy estimate on other settings}
We calibrate $g_c(0)$ once for each of the eight event--network combinations, then hold it fixed for the four other damping settings. For base-network F180, $g_c(0)=.021445/(.88751\cdot2.610)=.00926$~EUR/(MW\,s). At $k=.75$, adding the simulated fault-on charge of .011435~EUR to the estimated recovery charge gives .01577~EUR. Direct integration gives .01644~EUR.

Over the 32 held-out runs the mean absolute error is .000574~EUR per event. The median absolute percentage errors relative to the integrated delivery charge are 3.2\% for F100, 5.9\% for F180, 34.3\% for L350 and 9.4\% for B150. The largest relative error occurs for L350 at base impedance and $k=.75$. Its settling time falls from 1.655 to .345~s, but the charge accrued after load removal still reaches .002105~EUR. The normalized recovery cost rises from .00710 to .01697~EUR/(MW\,s). Reusing the baseline value predicts a total delivery charge of .001011~EUR against .002235~EUR from the meters. The optimization below therefore uses integrated delivery charges for every candidate.

\subsubsection{Electrical response to the four disturbances}
Table~\ref{tab:event} compares the original and selected base-network settings under identical obligations. One mEUR is $10^{-3}$~EUR. The unit prices in bus order are $(80,120,220,150)$ EUR/MWh. Each meter accumulates its own deficit. F180 produces the largest bill at both settings. The extra 80~ms changes both the energy missed during the fault and the recovery trajectory. During L350, units that supply more active power than scheduled can coexist with units that fall short. Summing the four signed deviations before taking the positive part would therefore change the purchased product.
\begin{table}[t]\centering\caption{Case I. Delivery after four events on the base network. Each pair gives original damping ($k=0$) followed by the selected setting ($k=.75$). Shortfall and charge include the event itself.}\label{tab:event}
\footnotesize\setlength{\tabcolsep}{4pt}\begin{tabular}{lrr|rr|rr}\toprule
 &\multicolumn{2}{c|}{$t_s$ (s)}&\multicolumn{2}{c|}{Shortfall (kWh)}&\multicolumn{2}{c}{Charge (mEUR)}\\
Event &0&.75&0&.75&0&.75\\\midrule
F100 & 2.220 & 0.710 & 0.1258 & 0.0678 & 17.67 & 9.20\\
F180 & 2.610 & 0.805 & 0.2352 & 0.1216 & 32.85 & 16.44\\
L350 & 1.655 & 0.345 & 0.0357 & 0.0119 & 5.60 & 2.24\\
B150 & 1.025 & 0.325 & 0.0214 & 0.0102 & 3.13 & 1.49\\
\bottomrule\end{tabular}\end{table}
Figures~\ref{fig:fault100}--\ref{fig:line150} show all four terminal measurements for these eight tests. The left margin shows the pre-event value. A voltage sag changes the power at the instant a fault is applied. Increasing VSM damping mainly changes the ensuing exchange of power and the oscillations after clearance. In F180, the original setting takes 2.610~s after clearance to settle. At $k=.75$ all four terminal quantities settle in 0.805~s. The integrated device shortfall falls from 0.2352 to 0.1216~kWh. The line opening has the smallest energy consequence of the four events.

\subsubsection{Checking the delivery integral and contraction bound}
\begin{figure}[t]\centering\includegraphics[width=\columnwidth]{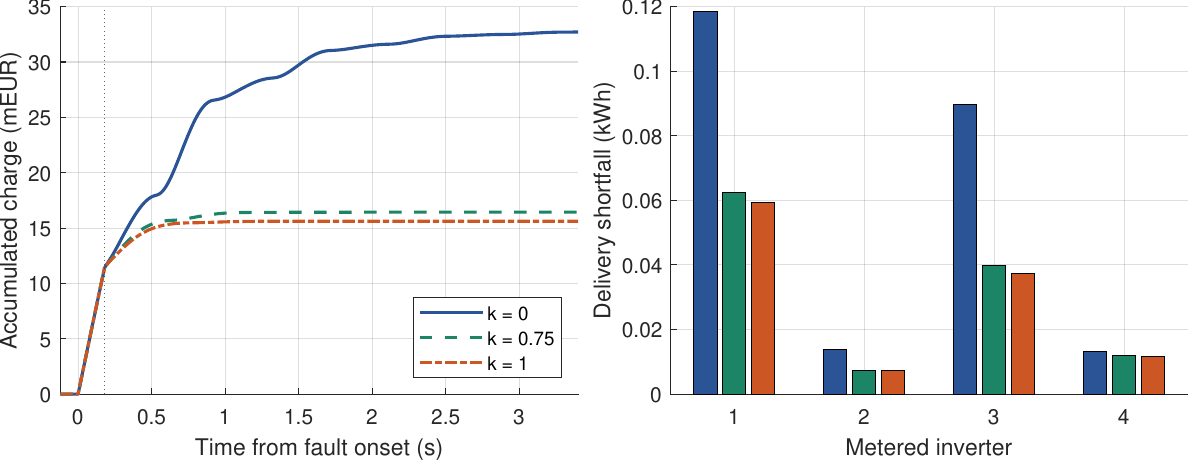}
\caption{Base-network F180. Cumulative charge for the four meters (left) and the energy missed by each inverter through the end of the record (right). The vertical line marks clearance.}\label{fig:cost}\end{figure}

Figure~\ref{fig:cost} shows how meter readings enter the integral for three settings of F180, including the selected controller. With the original damping, unit~1 misses 0.11843~kWh and unit~3 misses 0.08960~kWh. Netting all four meters at a common price would reduce the chargeable quantity to 0.08054~kWh. The difference matters whenever a balancing unit offsets another unit's deficit.

Table~\ref{tab:bound} checks the post-entry argument for F180. We record the first post-clearance sample in the invariant ellipsoid, then integrate the observed charge from entry until the end of the record. Equation~\eqref{eq:tail}, evaluated at entry, bounds the charge over the entire remaining trajectory. Each observed integral lies below its bound. The ellipsoid is conservative. At $k=0$ the outputs have already settled for nearly five seconds when entry is detected. This distinction is why the early trajectory is retained in the cost evaluation.
\begin{table}[t]\centering\caption{Base-network F180. Rate, sampled entry time after clearance, measured charge from entry through 8~s, and upper bound from entry to infinity. Both charges are in mEUR.}\label{tab:bound}
\footnotesize\begin{tabular}{rrrrr}\toprule
$k$ & $\alpha$ (s$^{-1}$)& $t_e$ (s)& Measured & Bound\\\midrule
0.00 & 0.0226 & 7.550 & 0.00012 & 1.261\\
0.25 & 0.0400 & 3.935 & 0.0002 & 1.559\\
0.50 & 0.0570 & 2.570 & 0.00019 & 1.716\\
0.75 & 0.0736 & 1.900 & 0.00021 & 1.875\\
1.00 & 0.0894 & 1.510 & 0.00032 & 1.989\\
\bottomrule\end{tabular}\end{table}

\subsubsection{From a single event to an hourly bill}
Weighting each event bill by its probability gives the hourly cost attributable to disturbances. Table~\ref{tab:menu} applies the same limits to each candidate. On the base network $k=.75$ is the only eligible setting. Its expected event charges are .000674~EUR/h for missed delivery, .000099~EUR/h for peak excursions and .000057~EUR/h for standby time. The charge is .001819~EUR/h below the $k=0$ baseline, which fails the operating limits. Although $k=1$ would be cheaper in expectation across the four events, its F180 overshoot exceeds the .60-pu operating limit.

\begin{table}[t]\centering\caption{Fixed dispatch. Worst performance over the four events and expected hourly charges (mEUR/h). $B$ is missed delivery, $C$ includes peak and delay. Bold indicates the least-cost eligible setting at equal configuration fees.}\label{tab:menu}
\scriptsize\setlength{\tabcolsep}{2.4pt}\begin{tabular}{rrrrrrrrc}\toprule
$\lambda$&$k$&$t_s$ (s)&$O$ (pu)&$H$ (pu)&$I_{\rm pk}$ (pu)&$B$&$C$&Eligible\\\midrule
1 & 0.00 & 2.610 & 0.888 & 1.008 & 1.941 & 1.378 & 2.649 & No\\
1 & 0.25 & 1.470 & 0.753 & 0.886 & 1.935 & 0.913 & 1.507 & No\\
1 & 0.50 & 0.810 & 0.647 & 0.846 & 1.931 & 0.747 & 1.026 & No\\
\textbf{1} & \textbf{0.75} & \textbf{0.805} & \textbf{0.582} & \textbf{0.811} & \textbf{1.927} & \textbf{0.674} & \textbf{0.830} & \textbf{Yes}\\
1 & 1.00 & 0.555 & 0.609 & 0.782 & 1.925 & 0.643 & 0.784 & No\\
1.25 & 0.00 & 2.385 & 0.816 & 0.936 & 1.950 & 1.332 & 2.392 & No\\
1.25 & 0.25 & 1.220 & 0.691 & 0.782 & 1.945 & 0.889 & 1.354 & No\\
1.25 & 0.50 & 0.855 & 0.593 & 0.739 & 1.941 & 0.733 & 0.959 & Yes\\
1.25 & 0.75 & 0.815 & 0.514 & 0.708 & 1.937 & 0.666 & 0.698 & Yes\\
\textbf{1.25} & \textbf{1.00} & \textbf{0.620} & \textbf{0.502} & \textbf{0.682} & \textbf{1.935} & \textbf{0.641} & \textbf{0.664} & \textbf{Yes}\\
\bottomrule\end{tabular}\end{table}
\begin{figure}[t]\centering\includegraphics[width=\columnwidth]{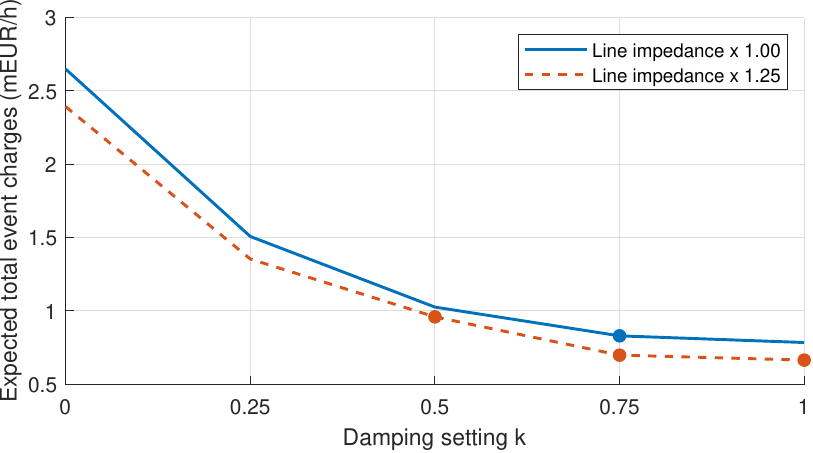}
\caption{Expected sum of delivery, peak, and delay charges versus damping. Filled circles identify settings satisfying every performance requirement for that network. The lines connect the five tested settings.}\label{fig:menu}\end{figure}

At $\lambda=1.25$, settings $.50,.75,1$ satisfy every requirement (Fig.~\ref{fig:menu}). With zero configuration fees, $k=1$ has the lowest expected bill, EUR~.000664/h. A linear fee $K(k)=\kappa k$ makes $.75$ preferable once $\kappa$ exceeds .0001353~EUR/h per unit of $k$, and $.50$ preferable above .001044~EUR/h per unit of $k$. At a crossing the adjacent settings tie. For example, with $\kappa=.00016$, $.75$ costs .000818~EUR/h including the configuration fee. For eligible settings on this network, the probability-weighted residual energy charge in \eqref{eq:tail}, initialized at the numerical terminal states, is below $3.0\times10^{-12}$~EUR/h.

\subsubsection{Does the cost comparison survive a change of fault type or meter price?}
A bus-3 fault between phases $b$ and $c$ changes the distribution of current among phases. We compare it with the three-phase fault at the same bus and clearing time. In the three-phase case $Z_f=.01+j.035$~pu is the per-phase shunt impedance. In the phase-pair case it is the impedance between the two conductors. The faults share the same pre-event state and fault-mode source impedances. The latter case assumes identical passive positive- and negative-sequence networks, balanced source commands and zero negative-sequence current command at unit~4.

Let $Z$ be the bus impedance matrix with fault-mode virtual impedances active and the fault branch open. Write $v^{\rm oc}$ for its positive-sequence voltage under the instantaneous source commands. With $b_3=(0,0,1,0)^\top$ selecting the faulted bus, the symmetrical-component connection~\cite{kirtley} gives
\begin{align}
 i_f^+ &=v^{\rm oc}_3/(2Z_{33}+Z_f), &
 v^+ &=v^{\rm oc}-Zb_3 i_f^+, \nonumber\\
 i_f^- &=-i_f^+, &
 v^- &=Zb_3 i_f^+ .
\end{align}
A direct three-phase nodal solve with the branch connected between $b$ and $c$ verifies both sequence transfer matrices. The controls and meters use cycle-average power $S_i=v_i^+\overline{I_i^+}+v_i^-\overline{I_i^-}$ on the common three-phase base. The PLL tracks $v_4^+$. We enforce the 2-pu current ceiling on the largest reconstructed phase RMS current of any inverter. This phasor check resolves fundamental-frequency imbalance. Converter switching, twice-frequency power ripple and hardware limiter response lie outside the model.

\begin{table}[t]\centering\caption{Fixed dispatch and $k=.75$. Metered delivery charge $B$ (mEUR/event) for three-phase and $b$--$c$ faults. $B'$ doubles only the unit~3 price, from 220 to 440~EUR/MWh. $I$ is maximum phase current (pu).}\label{tab:fault-type}
\footnotesize\setlength{\tabcolsep}{3.1pt}\begin{tabular}{rrlrrrrr}\toprule
$\lambda$ & ms & Fault & $O$ (MW)&$t_s$ (s)& $I$ &$B$&$B'$\\\midrule
1 & 100 & $3\phi$ & 0.493 & 0.710 & 1.915 & 9.20 & 14.11\\
1 & 100 & $b$--$c$ & 0.239 & 0.440 & 2.070 & 5.96 & 9.33\\
1 & 180 & $3\phi$ & 0.582 & 0.805 & 1.927 & 16.44 & 25.21\\
1 & 180 & $b$--$c$ & 0.389 & 0.735 & 2.121 & 10.49 & 16.37\\
1.25 & 100 & $3\phi$ & 0.417 & 0.500 & 1.925 & 8.97 & 13.80\\
1.25 & 100 & $b$--$c$ & 0.208 & 0.470 & 2.077 & 5.80 & 9.10\\
1.25 & 180 & $3\phi$ & 0.514 & 0.815 & 1.937 & 16.03 & 24.66\\
1.25 & 180 & $b$--$c$ & 0.355 & 0.480 & 2.125 & 10.21 & 15.96\\
\bottomrule\end{tabular}\end{table}
For the 180-ms base-network fault, changing the fault connection lowers the delivery charge from 16.44 to 10.49~mEUR (Table~\ref{tab:fault-type}). It also reduces the worst sharing deviation from .811 to .470~MW. Yet the maximum phase current rises from 1.927 to 2.121~pu, so the smaller bill is associated with a failed current screen. At fixed dispatch, each meter price has its own sensitivity $\partial B_c/\partial\pi_i=E_{ic}$. For the 180-ms three-phase event the four metered deficits are $(.06245,.00741,.03989,.01184)$~kWh in bus order. Changing any one tariff therefore reprices only that quantity. Its bill increment is exactly $220E_{3c}$, giving 8.77~mEUR for the three-phase fault and 5.88~mEUR for the phase-pair fault. The comparison covers both durations, both impedances and three damping settings. All 24 eligibility decisions agree at 5- and 2.5-ms integration steps.

\subsection{Case II. Can a better response unlock cheaper generation?}\label{sec:procure}
We now let the operator buy between .70 and 1.00~MW from unit~3 in steps of .05~MW on the $\lambda=1.25$ network. Units~2 and 4 retain their schedules. Unit~3 supplies .20~Mvar at each offer, and unit~1 balances. The generation offers are $(90,55,30,45)$~EUR/MWh in bus order. For the numerical totals we set $K(k)=0$ for $k=.50,.75,1$. We set the peak and delay fees to zero to isolate procurement and missed delivery. The overshoot, settling, sharing, and current limits continue to apply. Each of the 21 schedule--controller pairs faces the four design events (F100, F180, L350, B150). We also examine the effect of requiring the two phase-pair faults as additional hard constraints.

Each comparison serves the same scheduled demand of 1.81631~MW, with the same pre-event active and reactive consumption at \emph{each} bus. We take the bus demands from the $.85$-MW reference equilibrium. For each new schedule the power flow serves those fixed complex demands $S_{L,i}$, and the event simulation uses the shunt $Y_{L,i}=\overline{S_{L,i}}/|v_{i,e}|^2$. This preserves voltage dependence during a disturbance while matching pre-event service across purchases. All other line, fault, and controller parameters are as specified above.

\begin{table}[t]\centering
\caption{One-hour purchases serving identical pre-event loads. The first row is the best eligible purchase at $k=.50$. The last two rows are the best purchases at the two higher damping settings. $P_3$ and the worst overshoot $O$ are in MW. Generation and total cost are in EUR, delivery charge in mEUR.}\label{tab:dispatch}
\scriptsize\setlength{\tabcolsep}{3pt}
\begin{tabular}{rrrcrrr}\toprule
$k$ &$P_3$&$O$&Eligible&Generation&Delivery&Total\\\midrule
.50 & .85 & .593 & Yes & 83.63361 & .73279 & 83.63435\\
1 & .85 & .502 & Yes & 83.63361 & .64054 & 83.63425\\
.50 & 1.00 & .640 & No & 74.91932 & .80404 & 74.92013\\
.75 & 1.00 & .561 & Yes & 74.91932 & .72951 & 74.92005\\
1 & 1.00 & .496 & Yes & 74.91932 & .70268 & 74.92003\\\bottomrule
\end{tabular}\end{table}

At $k=.50$ the operator can accept .85~MW from unit~3. Every larger offer breaches the .600-MW overshoot ceiling (Fig.~\ref{fig:dispatch}). At 1.00~MW, retuning to $k=1$ cuts the worst peak from .640 to .496~MW and worst settling from .900 to .675~s. Both operating points satisfy the static constraints. It is the change in overshoot that makes the cheaper offer eligible. F180 sets the peak at the bus~3 meter for all three 1.00-MW comparisons. It occurs 95, 90 and 85~ms after clearance for $k=.50,.75,1$, respectively. At the initial .85-MW purchase and $k=.50$, the measured headroom below the ceiling is only .00749~MW. Repeating all 84 dispatch events at 2.5~ms preserved every eligibility decision. The largest peak difference from the 5-ms runs was below .000037~MW.

Table~\ref{tab:dispatch} distinguishes the two sources of savings. Changing damping alone at .85~MW saves .000092~EUR in the hour. Increasing the cheap unit's schedule by .15~MW then lowers the balancing unit's schedule from .22926 to .08244~MW. At the assumed offers the operator avoids buying .14683~MWh at 90~EUR/MWh and buys .15~MWh at 30~EUR/MWh instead. The small difference in MWh covers the change in losses. The generation purchase falls by 8.71429~EUR. Expected missed-delivery cost at the two selected schedules falls by a further .000030~EUR. Thus the saving before tuning fees is 8.71432~EUR, or 10.4\% of the original 83.63435~EUR bill. A common tuning fee leaves the euro difference unchanged. By \eqref{eq:hour-benefit}, an extra fee of 8.71432~EUR for the stronger setting would exhaust the saving for this hour. An operator restricted to the original dispatch could justify only .000092~EUR of extra fee from energy recovery. The 1.00-MW offer is the top of the tested offer list.

How much tuning does the operator need to buy? Of the three procurement settings tested, $k=.75$ is the first to admit the full 1.00~MW. Its .561-MW peak and .855-s settling time meet the limits. It achieves the same generation purchase as $k=1$. The additional move from $.75$ to $1$ saves just .0000268~EUR for the hour in expected missed delivery. An incremental tuning fee above that amount makes $.75$ the less expensive of those two policies.

The overshoot ceiling determines how much of the generation saving is available. Holding the other three limits fixed, raising the ceiling from .600 to .620 or .630~MW lets the original controller buy .90 or .95~MW from unit~3. The retuning benefit then falls to EUR~5.79 or EUR~2.89 for the hour. At a .650-MW ceiling both controllers can buy the full 1.00~MW. The generation purchases coincide and the remaining benefit is only EUR~.000101 in expected delivery charges. An operator can use this comparison to identify whether a controller upgrade can change procurement under its actual limits.

Adding the two bus-3 phase-pair faults changes the feasibility conclusion. We resimulated each of the 21 matched-load schedule--controller pairs at both durations. At 180~ms their peak phase currents ranged from 2.037 to 2.210~pu. Even the lowest, at .70~MW and $k=1$, exceeded the 2-pu ceiling. All 42 additional eligibility checks agreed at the finer time step. With these faults included the tested menu has no feasible purchase, so the EUR~8.71 saving cannot be claimed for that design basis.

\subsection{Cost across operating scenarios and over a scheduling day}\label{sec:methods}
\subsubsection{Benchmark decisions for a single operating hour}
What would another method purchase, and would that decision survive the same disturbances? We use the 0.85-MW fixed schedule for Case~I and the seven matched-load offers for Case~II. All methods face the same power flow, events, tariffs and hard limits. We apply the following decision rules before evaluating the selected policies.

\emph{Steady-state economic dispatch} minimizes the generation purchase subject to static power-flow and equipment limits, with the installed procurement damping $k=.50$. This implements the generation-cost objective of standard AC optimal power flow~\cite{matpower} on the discrete offer menu. \emph{Transient-screened dispatch} also keeps $k=.50$, but tests every offer against all four events and chooses the least expensive feasible purchase including expected missed delivery. It represents the fixed-controller approach to transient-constrained dispatch~\cite{yuan}. Both methods can change the schedule.

\emph{Small-signal tuning} chooses the damping that maximizes the local decay rate $\sigma=-\max_j\re\lambda_j(A_e)$, where $A_e$ is the post-event Jacobian at equilibrium. Eigenvalue-based microgrid controller tuning is studied in~\cite{eberlein}. Our implementation uses centered state perturbations of $10^{-6}$ in model coordinates to evaluate $A_e$. In Case~I the dispatch is given. In Case~II the sequential rule first purchases the cheapest static offer and then optimizes $\sigma$ at that offer. It has the same seven offers and three damping options as the proposed joint rule.

\emph{Direct nonlinear search} is a reference with the same decision freedom and economic objective as the proposed method. It enumerates the entire menu and minimizes cost over the candidates whose simulated outputs meet the operating limits. The proposed rule uses the RK4 event records and additionally requires entry into the invariant contraction region. For independent scoring we reintegrate every candidate using MATLAB \texttt{ode45}, restarting at each switch (relative tolerance $10^{-9}$, absolute tolerance $10^{-11}$, maximum step .02~s). We sample outputs every 2.5~ms, integrate each meter's deficit separately on each continuous segment and score all selected policies on these same trajectories. Direct search uses these trajectories for selection as well.

\begin{table*}[t]\centering
\caption{Conventional and proposed decisions in the common nonlinear simulation at zero tuning fees. An event passes if all static and electrical limits are met. Fewer than four passes indicates an ineligible policy. $P_3$ and $O$ are in MW, $\sigma$ in s$^{-1}$.}\label{tab:method-results}
\footnotesize\setlength{\tabcolsep}{4pt}\begin{tabular}{lrrrrrrr}\toprule
Selection rule & $P_3$ & $k$ & Worst $t_s$ (s) & Worst $O$ & $\sigma$ & Events passed & One-hour cost\\\midrule
\multicolumn{8}{l}{\emph{Case I. Fixed schedule, base impedance. Cost is expected delivery, peak and standby charges (mEUR).}}\\
Original controller, fixed $k$ & 0.85 & 0.00 & 2.6075 & 0.888 & 1.57 & 0/4 & 2.6482\\
Small-signal tuning & 0.85 & 1.00 & 0.5550 & 0.609 & 6.49 & 3/4 & 0.7841\\
Direct nonlinear search & 0.85 & 0.75 & 0.8025 & 0.582 & 5.25 & 4/4 & 0.8295\\
\textbf{Proposed cost-based selection} & 0.85 & 0.75 & 0.8025 & 0.582 & 5.25 & 4/4 & 0.8295\\
\midrule
\multicolumn{8}{l}{\emph{Case II. Procurement, $1.25$ times base line impedance. Cost is generation plus expected missed delivery (EUR).}}\\
Steady-state economic dispatch & 1.00 & 0.50 & 0.8975 & 0.640 & 4.03 & 3/4 & 74.92013\\
Transient-screened dispatch, fixed controller & 0.85 & 0.50 & 0.8550 & 0.593 & 4.02 & 4/4 & 83.63435\\
Economic dispatch followed by small-signal tuning & 1.00 & 1.00 & 0.6750 & 0.496 & 6.53 & 4/4 & 74.92003\\
Direct nonlinear search & 1.00 & 1.00 & 0.6750 & 0.496 & 6.53 & 4/4 & 74.92003\\
\textbf{Proposed cost-based selection} & 1.00 & 1.00 & 0.6750 & 0.496 & 6.53 & 4/4 & 74.92003\\
\bottomrule\end{tabular}\end{table*}
\begin{figure}[!t]\centering\includegraphics[width=\columnwidth]{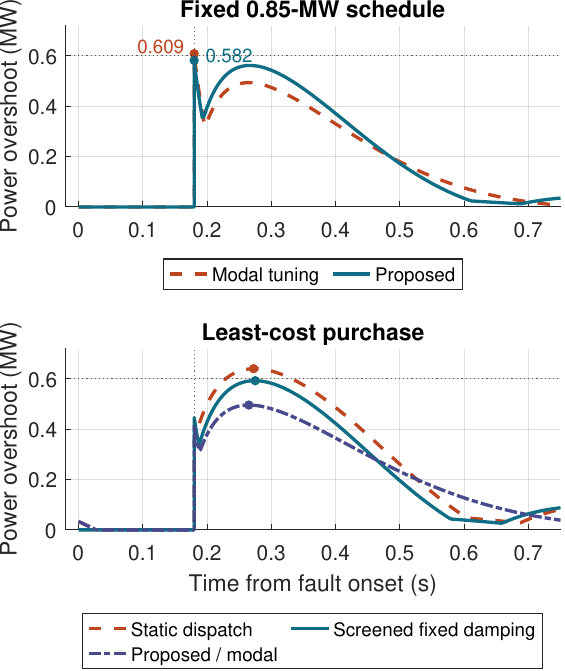}
\caption{Independent comparison for the 180-ms bus-3 fault. Each curve shows the largest positive deviation of any inverter's active power from its own schedule. The vertical line marks clearance and the horizontal line marks the 0.600-MW operating ceiling. In the lower panel the proposed method, direct search and sequential modal tuning give coincident traces.}\label{fig:method-results}\end{figure}

At fixed dispatch, modal tuning gives the fastest local decay and shortest worst-case settling time on the base network (Table~\ref{tab:method-results}). Its nominal bill is also lower. Its .609-MW overshoot in F180 disqualifies the policy. The proposed rule selects $.75$, limits the overshoot to .582~MW and passes all four events. Direct nonlinear search selects the same setting. At $1.25$ times base line impedance both modal tuning and the proposed rule select $k=1$ and pass with zero fees. With the previously specified $\kappa=.00016$~EUR/h per unit of $k$, both decisions remain feasible, but the proposed rule selects $.75$. Their one-hour bills including the fee are .8181~mEUR for the proposed rule and .8241~mEUR for modal tuning.

For procurement, steady-state economic dispatch selects 1.00~MW at $k=.50$. Its .640-MW F180 overshoot makes the low bill unattainable under the specified limits (Fig.~\ref{fig:method-results}). Screening the offers with the installed controller yields a feasible EUR~83.63 purchase. The proposed method saves EUR~8.71 against \emph{this feasible fixed-controller baseline}. Sequential dispatch with modal tuning and direct nonlinear search both match the proposed EUR~74.92 result when tuning is free. With $\kappa=.00016$, the sequential method retains $k=1$ and costs EUR~74.920187 for the hour. The proposed method and direct search select $.75$ and cost EUR~74.920174. Most of the purchasing gain thus comes from allowing retuning. Relative to direct nonlinear enumeration, the proposed method matches the tested optimum and supplies the residual delivery-charge bound in \eqref{eq:tail}. Computation time was outside this comparison.

\subsubsection{Which strategy wins as the operating conditions change?}
We vary five inputs independently. Scheduled nodal active and reactive demands are 100 or 105\% of the matched reference loads in Section~\ref{sec:procure}. The line impedance multiplier is 1 or 1.25. The longer bus-3 three-phase fault lasts 140, 180 or 220~ms. The 100-ms fault, 350-ms load pulse and 150-ms line opening remain in every screen with their original hourly probabilities. Unit~3 offers energy at 30 or 60~EUR/MWh. The hourly damping fee is $K(k)=\kappa k$ for $\kappa=0$ or 1~EUR per unit of $k$ per hour. These illustrative inputs give 12 physical operating conditions and four price--fee pairs per condition.

Each strategy can buy from the same seven offers. The fixed-controller benchmark optimizes dispatch at the installed $k=.50$. For a stronger modal benchmark than the one-shot sequence above, we optimize local decay at \emph{each} offer, screen all seven resulting pairs, and choose the cheapest feasible pair. The joint rule optimizes the hourly cost over all 21 pairs that meet its entry and electrical tests. All three pay for the same scheduled service, device deficits and damping. We score the selected policies using independently integrated trajectories. Across 504 distinct event runs the RK4 and adaptive-solver pass/fail decisions agree. Direct enumeration of the adaptive-solver results gives the same minimum as joint selection in all 40 scenarios admitting a purchase.

\begin{table}[!t]\centering
\caption{Expected cost (EUR for one hour) at the 12 physical operating conditions, with $c_3=30$ EUR/MWh and $\kappa=1$. A dash denotes no eligible offer. The last column gives the proposed purchase (MW) and damping.}\label{tab:scenario-screen}
\scriptsize\setlength{\tabcolsep}{2.9pt}\begin{tabular}{rrrrrrr}\toprule
Load (\%) & $\lambda$ & Fault (ms) & Fixed .50 & Modal & Proposed & $(P_3,k)$\\\midrule
100 & 1 & 140 & 75.30 & 75.80 & 75.30 & $1.00,\,0.50$\\
100 & 1 & 180 & --- & 75.80 & 75.80 & $1.00,\,1.00$\\
100 & 1 & 220 & --- & --- & --- & ---\\
\addlinespace[2pt]
100 & 1.25 & 140 & 75.42 & 75.92 & 75.42 & $1.00,\,0.50$\\
100 & 1.25 & 180 & 84.13 & 75.92 & 75.67 & $1.00,\,0.75$\\
100 & 1.25 & 220 & --- & 81.71 & 81.71 & $0.90,\,1.00$\\
\addlinespace[2pt]
105 & 1 & 140 & 83.42 & 83.92 & 83.42 & $1.00,\,0.50$\\
105 & 1 & 180 & --- & 83.92 & 83.92 & $1.00,\,1.00$\\
105 & 1 & 220 & --- & --- & --- & ---\\
\addlinespace[2pt]
105 & 1.25 & 140 & 83.53 & 84.03 & 83.53 & $1.00,\,0.50$\\
105 & 1.25 & 180 & 92.28 & 84.03 & 83.78 & $1.00,\,0.75$\\
105 & 1.25 & 220 & --- & 92.78 & 92.78 & $0.85,\,1.00$\\
\bottomrule\end{tabular}\end{table}

\begin{figure}[!t]\centering\includegraphics[width=\columnwidth]{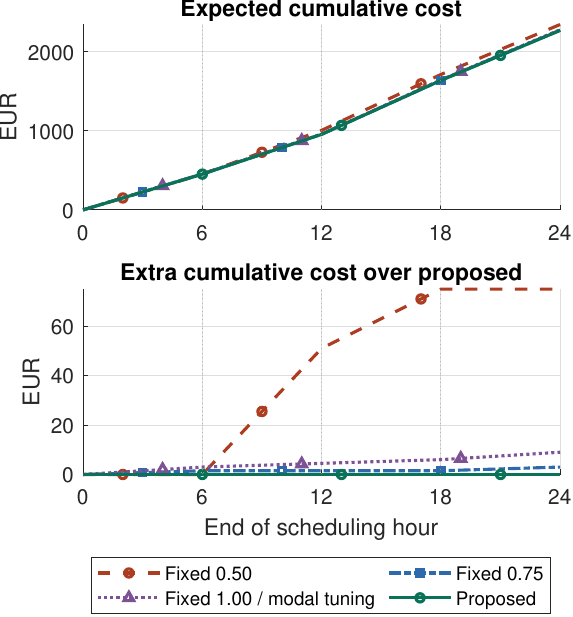}
\caption{Operating cost through each scheduling hour at $\kappa=1$. The upper panel shows accumulated generation, expected missed delivery and damping charges. The lower panel shows each strategy's extra cost relative to joint selection. Vertical lines mark the six-hour changes in operating conditions. Fixed $k=1$ and modal tuning select identical policies on this day.}\label{fig:scenario-day}
\end{figure}

Table~\ref{tab:scenario-screen} shows where tuning adds value. With nominal load and $\lambda=1.25$, the fixed controller buys the full 1.00~MW at 140~ms, only .85~MW at 180~ms, and has no eligible offer at 220~ms. Joint selection buys 1.00, 1.00 and .90~MW, respectively. At 220~ms on the base-impedance network, all three strategies exhaust their offer menus at both loads. No savings are assigned when a baseline cannot serve the hour.

Across all 48 combinations, fixed damping and joint selection are both eligible in 24. Joint selection saves EUR~3.96--8.75 per hour in eight of those comparisons. In eight more, only the expected delivery charge changes, by less than EUR~.00011. The other eight are ties. Joint selection also serves 16 scenarios in which the installed controller admits no purchase. Modal tuning and joint selection both serve 40 scenarios. Joint selection saves EUR~.25--.50 per hour to the nearest cent in 12, all with priced damping. They tie in the other 28, including all 20 feasible comparisons with free damping. Thus optimizing damping for the fastest local decay can buy more tuning than the dispatch actually needs.

\subsubsection{What does the operator pay over 24 hours?}
We accumulate each policy's hourly decisions on one illustrative day with $\lambda=1.25$. For hours 1--6, 7--12, 13--18 and 19--24, respectively, the triples (load percentage, longer fault duration in ms, unit-3 price in EUR/MWh) are $(100,140,30)$, $(105,180,30)$, $(105,180,60)$ and $(100,140,60)$. Each hour starts at its scheduled equilibrium. Dispatch and damping can change at hourly boundaries with no switching charge, ramp constraint or inter-hour storage coupling. For strategy $s$ the plotted expected expenditure through hour $H$ is
\begin{equation}
 A_s(H)=\sum_{h=1}^{H}\left[G_h(u_{s,h})+\sum_c h_c B_{c,h}(u_{s,h},k_{s,h})+\kappa k_{s,h}\right].
 \label{eq:day-cost}
\end{equation}
Here $h_c$ is the event probability in each hour. The 24-hour curve combines committed purchases with delivery charges averaged over the specified event probabilities. The procurement contract uses the energy component of \eqref{eq:map}. Overshoot and settling affect procurement through the admissible offers.

\begin{table*}[!t]\centering
\caption{Summary for the 24-hour schedule. All monetary entries are EUR. At $\kappa=1$, excess cost is each strategy's total minus the proposed total. The last column reoptimizes each strategy at $\kappa=0$. Totals and differences are rounded after summation.}\label{tab:day-summary}
\footnotesize\setlength{\tabcolsep}{4pt}\begin{tabular}{lrrrrrrr}\toprule
 & & \multicolumn{5}{c}{Priced damping ($\kappa=1$)} & Free damping\\
\cmidrule(lr){3-7}
Strategy & Hours feasible & Generation & Expected delivery charge & Damping & Total & Excess cost & Total\\\midrule
Screened dispatch, fixed $k=.50$ & 24/24 & 2333.39 & 0.0180 & 12.00 & 2345.41 & 75.00 & 2333.41\\
Screened dispatch, fixed $k=.75$ & 24/24 & 2255.39 & 0.0171 & 18.00 & 2273.41 & 3.00 & 2255.41\\
Screened dispatch, fixed $k=1$ & 24/24 & 2255.39 & 0.0165 & 24.00 & 2279.41 & 9.00 & 2255.41\\
Dispatch with modal tuning & 24/24 & 2255.39 & 0.0165 & 24.00 & 2279.41 & 9.00 & 2255.41\\
\textbf{Proposed joint selection} & 24/24 & 2255.39 & 0.0179 & 15.00 & 2270.41 & 0.00 & 2255.41\\
\bottomrule\end{tabular}\end{table*}

During hours 7--18, the 1.00-MW offer peaks .631~MW above schedule at $k=.50$, exceeding the .600-MW limit. Setting $k=.75$ reduces the peak to .553~MW with .855-s settling and retains the full purchase. The fixed controller must buy only .85~MW from unit~3 in those hours. Outside that block, $k=.50$ admits the full purchase. Joint selection therefore uses $.50,.75,.75,.50$ over the four blocks. Modal tuning uses $k=1$ throughout. It buys the same generation as joint selection and saves EUR~.00145 in expected delivery charges across the day, at an extra EUR~9.00 in damping fees. Against fixed $.50$, joint selection saves EUR~78.00 on generation and spends EUR~3.00 more on damping. Figure~\ref{fig:scenario-day} shows when those differences accrue. Holding the best constant setting, $k=.75$, costs an extra EUR~3.00 relative to hourly selection. Table~\ref{tab:day-summary} reconciles the endpoints and repeats the comparison with free damping.

\section{Conclusion}
At fixed dispatch, the integrated deficit at each inverter prices missed delivery. The contract can separately price excess overshoot and the time that reserve must remain on standby. In the procurement study, the largest saving arose when retuning made a cheaper offer feasible. On the illustrative day the joint strategy cut the generation purchase by EUR~78.00 relative to fixed $k=.50$ and paid EUR~3.00 more for damping. Against modal tuning it bought the same generation and saved EUR~9.00 to the nearest cent by scheduling a lower damping setting whenever the transient limits allowed it. Free tuning removed that advantage over modal tuning. More severe faults can exhaust the entire tested menu. At base impedance no offer passed the 220-ms three-phase fault screen, and adding the 180-ms phase-pair fault at the reference procurement condition breached the phase-current limit for every offer and setting. These figures apply to the four-state simulation and illustrative prices. Site-specific offers, controller costs, and measurements with the installed limiter and protection determine the value of retuning in operation.
\appendices
\section{Computing the contraction bound for the four-state model}\label{app:certificate}
After phasor elimination each active power is a real sum of complex exponentials in pairwise phase differences. Accordingly the post-event field can be written
\begin{equation}
 F(x)=b+Ax+\re\sum_n c_n\exp(j d_n^\top x).
 \label{eq:harm}
\end{equation}
The vectors $d_n$ select differences of the converter angles, including the fixed reference angle. To construct $c_n$, let the four complex source amplitudes, with phases removed, be $a_l$. If $v_i=\sum_l H_{il}a_le^{j\delta_l}$ and $I_i=\sum_l G_{il}a_le^{j\delta_l}$, the coefficient of $\exp(j(\delta_l-\delta_m))$ in $P_i$ is $H_{il}\overline{G_{im}}a_l\overline{a_m}$. Multiplying these coefficients by the gains in the droop and swing equations gives the corresponding rows of $c_n$. The PLL row follows from $\im(v_4e^{-j\delta_4})$.

For the stable linearization $J_e=J_F(x_e)$ solve $J_e^\top M+MJ_e=-I$ and factor $M=R^\top R$. Let $\mu_2(N)=\lambda_{\max}((N+N^\top)/2)$, and put
\begin{align}
 a_0&=-\mu_2(RJ_eR^{-1}),\\
 L_J&=\sum_n \|R c_n\|_2\,\|d_n^\top R^{-1}\|_2^2 .
\end{align}
The difference between two complex exponentials of real arguments has magnitude at most the difference between their arguments in absolute value. Differentiating \eqref{eq:harm} thus bounds $\|R(J_F(x)-J_e)R^{-1}\|_2$ by $L_J\|R(x-x_e)\|_2$. We take $r=.99 a_0/(2L_J)$ and $\alpha=a_0/2$. This choice establishes \eqref{eq:contr} throughout the ellipsoid. Along a radius from $x_e$ the squared metric distance has derivative at most $-2\alpha\|R(x-x_e)\|^2$, proving inward flow at its boundary. The same exponential expansion for $h_i$ gives the computable upper bound $L_i\le\sum_n |c^P_{in}|\|d_n^\top R^{-1}\|_2$. These bounds can be conservative when several harmonics cancel. Their role here is to bound the unobserved tail after entry. Fault-on overshoots and early recovery are obtained from the switched trajectories.


\begin{thebibliography}{9}
\bibitem{badesa} L. Badesa, F. Teng, and G. Strbac, “Optimal portfolio of distinct frequency response services in low-inertia systems,” \emph{IEEE Trans. Power Syst.}, vol. 35, no. 6, pp. 4459--4469, 2020. \href{https://doi.org/10.1109/TPWRS.2020.2997194}{doi:10.1109/TPWRS.2020.2997194}.
\bibitem{yuan} W. Yuan \emph{et al.}, “Transient stability constrained distributed optimal dispatch for microgrids: A state-based potential game approach,” \emph{IET Renewable Power Generation}, vol. 17, pp. 1609--1621, 2023. \href{https://doi.org/10.1049/rpg2.12698}{doi:10.1049/rpg2.12698}.
\bibitem{con} H. Tsukamoto, S.-J. Chung, and J.-J. E. Slotine, “Contraction theory for nonlinear stability analysis and learning-based control: A tutorial overview,” \emph{Annual Reviews in Control}, vol. 52, pp. 135--169, 2021. \href{https://www.sciencedirect.com/science/article/pii/S1367578821000766}{Publisher version}.
\bibitem{matpower} R. D. Zimmerman and C. E. Murillo-S\'anchez, \emph{MATPOWER User's Manual}, sec.~6.1. \href{https://matpower.app/manual/matpower/StandardACOPF.html}{Standard AC optimal power flow}.
\bibitem{eberlein} S. Eberlein and K. Rudion, “Small-signal stability modelling, sensitivity analysis and optimization of droop controlled inverters in LV microgrids,” \emph{Int. J. Electr. Power Energy Syst.}, vol.~125, Art.~106404, 2021. \href{https://doi.org/10.1016/j.ijepes.2020.106404}{doi:10.1016/j.ijepes.2020.106404}.
\bibitem{kirtley} J. L. Kirtley, Jr., \emph{Introduction to Symmetrical Components}, ch.~4 of \emph{Introduction to Electric Power Systems}, MIT OpenCourseWare, 2011. \href{https://ocw.mit.edu/courses/6-061-introduction-to-electric-power-systems-spring-2011/7603169f5d8514b769a46fa900b79a57_MIT6_061S11_ch4.pdf}{Course notes}.
\end{thebibliography}
\end{document}